\documentclass[runningheads]{llncs}

\usepackage[mobile]{eccv}

\usepackage{eccvabbrv}

\usepackage{graphicx}
\usepackage{booktabs}

\usepackage[accsupp]{axessibility}  

\usepackage[breaklinks,colorlinks,citecolor=eccvblue]{hyperref}
\usepackage{orcidlink}

\usepackage{xcolor}
\usepackage{pifont}
\usepackage{multirow}
\usepackage{makecell}
\usepackage{ragged2e}
\usepackage{fontawesome5}
\usepackage{tabularx}
\usepackage{threeparttable}
\usepackage{array}
\usepackage{fvextra}
\usepackage{listings}

\newcommand{\cmark}{\textcolor{green!60!black}{\ding{51}}}
\newcommand{\xmark}{\textcolor{red!75!black}{\ding{55}}}
\newcommand{\pmark}{%
  \textcolor{orange!85!black}{%
    \raisebox{0.04ex}{\scalebox{1.3}{$\boldsymbol{\circ}$}}%
  }%
}

\newcolumntype{L}{>{\raggedright\arraybackslash}X}
\newcolumntype{Y}{>{\RaggedRight\arraybackslash}X}
\newcolumntype{P}[1]{>{\RaggedRight\arraybackslash}p{#1}}

\lstdefinelanguage{json}{
  basicstyle=\ttfamily\scriptsize,
  showstringspaces=false,
  breaklines=true,
  breakatwhitespace=false,
  columns=fullflexible,
  keepspaces=true,
  morestring=[b]",
  morecomment=[l]{//},
  morecomment=[s]{/*}{*/},
  stringstyle=\color{black},
  commentstyle=\color{gray},
}
\begin{document}

\title{GenRA: End-to-end Framework for LLM-Driven Animation of Rigged 3D Models} 
\titlerunning{GenRA: LLM-Driven Animation of Rigged 3D Models}

\author{Andrii Yaroshevych\inst{1,2}\orcidlink{0009-0001-4766-9954} \and
Pavlo Kryven\inst{1,2}\orcidlink{0009-0001-1867-8595} \and
Mariya Hirna\inst{1}\orcidlink{0009-0003-7941-5929} \and \\
Maksym Shamrai\inst{1,3}\orcidlink{0000-0003-0730-494X}}

\authorrunning{A.~Yaroshevych et al.}

\institute{MacPaw AI\&Research, Kyiv, Ukraine 
\and
Ukrainian Catholic University, Lviv, Ukraine
\and
Institute of Mathematics of NAS of Ukraine, Kyiv, Ukraine
}

\maketitle

\begin{abstract}
Animating arbitrary rigged 3D assets remains labor-intensive, while existing generative methods rarely provide asset compatibility, language-based control, iterative refinement, or preservation of production assets. We present GenRA\footnote{\faGithub\ Project page: \url{https://macpaw.github.io/GenRA/}}, an end-to-end framework for generating and editing skeletal animations on user-provided assets. GenRA conditions a multimodal large language model on the rig hierarchy and bind pose, multiview renders, natural-language instructions, and optional motion demonstrations compactly represented through keyframe decimation. The model predicts sparse joint-transformation keyframes, which are converted into smooth animation curves and authored into the original asset without modifying its geometry, skinning, or rig hierarchy. GenRA requires neither task-specific training nor retargeting and supports zero- and few-shot generation with localized, compositional, temporal, and quantitative refinements. Across 1,080 blind judgments on 40 diverse assets, GenRA achieves a 74.5\% tie-aware preference rate over Puppeteer and reduces median generation time by 83\% and cost by 84\%.

\keywords{3D animation \and large language models \and motion generation}
\end{abstract}

\begin{figure*}
    \centering
    \includegraphics[width=0.935\textwidth]{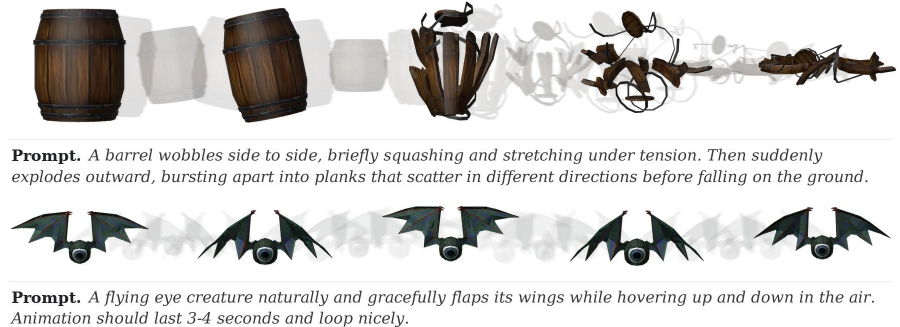}
    \caption{Example animations of generic rigged 3D assets generated by GenRA.}
    \label{fig:teaser}
\end{figure*}

\section{Introduction}
3D animation is fundamental to digital media, enabling expressive characters for film, virtual reality, and video games~\cite{mourot2022survey}. However, producing high-quality motion for arbitrary 3D assets remains labor-intensive and requires substantial expertise~\cite{jacobson2014skinning,song2025puppeteer}. Animators typically control an asset through a \emph{rig}, a hierarchy of interconnected joints that defines its pose and deforms its geometry through skinning~\cite{baran2007automatic,jacobson2014skinning}. Motion is then authored through keyframing, motion-capture, and iterative refinement of joint transformations over time~\cite{cohan2024flexible}. This effort motivates generative methods that translate high-level intent, including natural-language instructions, into animation with less manual intervention~\cite{guo2022generating,zhang2024motiondiffuse}. For practical authoring, however, generated motion must preserve the source asset and respect its specific articulation, and, ideally, support targeted revision.

Prior work only partly meets these requirements. Many text-conditioned motion models assume canonical human skeletons or category-specific training data~\cite{guo2022generating,zhang2024motiondiffuse,wang2025animo,zhu2026motiongpt3}, while broader approaches rely on trained motion priors, video reconstruction, or re-rigging and optimization~\cite{gat2025anytop,lee2025dragon,huang2025animax,song2025puppeteer,xie2026animamimic}. Generating keyframes for an existing rig offers a complementary direction~\cite{huang2023realtime}, but fine-grained, iterative language editing has not been demonstrated across diverse asset types. Generally, existing methods do not jointly provide training-free animation generation, detailed language control, localized refinement, optional motion exemplars, and duration control while preserving and directly authoring motion into the asset. Section~\ref{sec:related_work} and Table~\ref{tab:method_comparison} provide a detailed comparison.

We introduce GenRA, a training-free framework for text-conditioned generation and refinement of skeletal animation on user-provided assets. A multimodal large language model (LLM) is conditioned on the rig hierarchy and bind pose, multiview renders, a motion instruction, and optional asset-specific motion examples. It predicts sparse transformation keyframes that are reconstructed into smooth animation curves and authored in the input Universal Scene Description (USD) file. We use USD for its open-source availability and broad support in established 3D content-creation tools~\cite{pixar2026usdintro}. By generating motion in the asset's native joint space, the pipeline requires neither retargeting nor manual pose alignment and leaves the asset's geometry, rig, and skinning unchanged. Example animations are shown in Figure~\ref{fig:teaser}. Additionally, it supports zero- and few-shot generation, explicit duration control, and multi-turn refinement of specific joints, time intervals, or motion magnitudes while retaining prior motion elsewhere.

Our contributions are threefold: (i) a unified, training-free framework for detailed language-conditioned animation and localized iterative editing across diverse rigs, with fine-grained control; (ii) compact rig and motion representations that combine structural and visual context with keyframe-decimated exemplars and yield editable per-joint translation, rotation, and scale animation; and (iii) an evaluation comprising 1,080 blind judgments on 40 assets, in which GenRA attains a 74.5\% tie-aware preference rate over Puppeteer~\cite{song2025puppeteer}, the closest open-source baseline, and is preferred in every evaluated model category and rig-complexity group. Under the evaluated deployment configuration, GenRA also reduces median generation time by 83\% and median processing cost by 84\%.

\section{Related Work}
\label{sec:related_work}
\begin{table*}[t]
\centering
\begin{threeparttable}
\caption{Comparison of rig-based generative animation methods.}
\label{tab:method_comparison}

\scriptsize
\setlength{\tabcolsep}{1.2pt}
\renewcommand{\arraystretch}{1.10}

\begin{tabular*}{\textwidth}{@{\extracolsep{\fill}}
    P{2.35cm}
    P{2.40cm}
    P{2.30cm}
    P{1.20cm}
    c
    c
    c
    c@{}}
\toprule
\textbf{Work} &
\textbf{Method} &
\textbf{Conditioning} &
\textbf{Scope} &
\textbf{Ex.} &
\textbf{Dur.} &
\textbf{G/R} &
\textbf{Edit} \\
\midrule

AniMo~\cite{wang2025animo}
& Motion transformer
& Text + species type
& Animals
& \xmark
& \xmark
& \xmark/\xmark
& \xmark \\
\addlinespace[1.5pt]

Motion Avatar~\cite{zhang2024motionavatar}
& LLM planner + learned models
& Text
& Humans, animals
& \xmark
& \xmark
& \xmark/\xmark
& \xmark \\
\addlinespace[1.5pt]

MotionGPT3~\cite{zhu2026motiongpt3}
& LLM + diffusion
& Text or motion
& Humans
& \pmark
& \xmark
& \xmark/\xmark
& \pmark \\
\addlinespace[1.5pt]

Sketch2Anim~\cite{zhong2025sketch2anim}
& Latent diffusion
& Sketches + text
& Humans
& \xmark
& \xmark
& \xmark/\xmark
& \cmark \\
\addlinespace[1.5pt]

AnyTop~\cite{gat2025anytop}
& Topology-aware diffusion
& Skeleton structure
& Diverse skeletons
& \xmark
& \xmark
& \xmark/\cmark
& \pmark \\
\addlinespace[1.5pt]

Dragon~\cite{lee2025dragon}
& Scalable interpolant transformer
& Text + skeleton
& Diverse creatures
& \xmark
& \pmark
& \xmark/\cmark
& \xmark \\
\addlinespace[1.5pt]

RigMo~\cite{zhang2026rigmo}
& Diffusion transformer
& Mesh sequence
& Diverse meshes
& \pmark
& \pmark
& \pmark/\xmark
& \pmark \\
\addlinespace[1.5pt]

Puppeteer~\cite{song2025puppeteer}
& Video optimization
& Text + static mesh + video
& Diverse meshes
& \xmark
& \pmark
& \cmark/\xmark
& \xmark \\
\addlinespace[1.5pt]

AnimaMimic~\cite{xie2026animamimic}
& Video optimization + physics
& Text + static mesh + video
& Diverse meshes
& \xmark
& \pmark
& \cmark/\xmark
& \xmark \\
\addlinespace[1.5pt]

AnimaX~\cite{huang2025animax}
& Video--pose diffusion
& Text + rigged mesh + renders
& Diverse meshes
& \xmark
& \xmark
& \cmark/\cmark
& \xmark \\
\addlinespace[1.5pt]

Huang et al.~\cite{huang2023realtime}
& LLM
& Text + rig + examples
& Diverse skeletons
& \cmark
& \pmark
& \cmark/\cmark
& \xmark \\
\addlinespace[1.5pt]

\midrule

\textbf{GenRA}
& \textbf{Multimodal LLM}
& \textbf{Text + rig + renders}
& \textbf{Diverse assets}
& \cmark
& \cmark
& \cmark/\cmark
& \cmark \\

\bottomrule
\end{tabular*}

\begin{tablenotes}[flushleft]
\scriptsize
\item[] \cmark\ supported; \pmark\ partial or task-specific support; \xmark\ unsupported or not demonstrated. Conditioning lists the inputs supplied to each method. \textit{Ex.} denotes support for motion exemplars; \textit{Dur.} duration control; \textit{G/R} preservation of input geometry and rig; and \textit{Edit} method-level iterative refinement.
\end{tablenotes}
\end{threeparttable}

\end{table*}

A fundamental design choice in generative animation is motion representation. Geometry-based methods generate dynamic shapes without the use of a skeleton~\cite{jiang2024animate3d}, but often operate on a separate dynamic representation rather than preserving the asset geometry. This can limit downstream editing and production use and introduce spatial or temporal inconsistencies, including appearance drift and flicker~\cite{zhang2024fourdiffusion}. Rig-based methods instead encode motion as transformations of joints within a skeletal hierarchy, providing semantically and anatomically meaningful control compatible with established animation workflows~\cite{baran2007automatic,jacobson2014skinning}. Accordingly, most motion-generation methods operate in skeletal space~\cite{khani2025motiongeneration,zhu2024humanmotionsurvey}.

Existing rig-based methods vary in structural assumptions and target domains. Many remain category-specific, reflecting the prevalence of high-quality datasets for humans and animals. AniMo~\cite{wang2025animo} generates text-conditioned animal motion across species, while Sketch2Anim~\cite{zhong2025sketch2anim} derives editable human motion from storyboard sketches. AnyTop~\cite{gat2025anytop} supports diverse skeletal topologies but lacks text conditioning, whereas How to Move Your Dragon~\cite{lee2025dragon} combines target skeletons with part-aware language control across varied creatures. Other methods construct or modify the asset: Motion Avatar~\cite{zhang2024motionavatar} integrates avatar generation, auto-rigging, motion synthesis, and retargeting through an LLM planner, while RigMo~\cite{zhang2026rigmo} jointly infers rigging and motion from deforming meshes.

A related line of work uses language or learned pose priors for skeletal motion. Specifically, Huang et al.~\cite{huang2023realtime} serialize the hierarchy of an existing rig and use asset-specific animation examples to generate keyframes for root translation and child-joint rotation, demonstrated on animal and humanoid models. MotionGPT3~\cite{zhu2026motiongpt3} instead treats human motion as a second modality, predicting continuous motion latents through a diffusion head conditioned on a language backbone. AnimaX~\cite{huang2025animax} jointly generates multiview RGB videos and pose maps, triangulates the latter into 3D joint trajectories, and applies inverse kinematics to the input rig. However, none demonstrates localized, multi-turn language refinement across diverse production assets.

A separate direction animates broad classes of static meshes by auto-rigging and optimizing joint motion against text-conditioned video priors. Puppeteer~\cite{song2025puppeteer} auto-rigs the input mesh and optimizes joint motion against synthesized monocular video through differentiable rendering. AnimaMimic~\cite{xie2026animamimic} extends this design with differentiable soft-body simulation to model non-rigid deformation. These approaches retain the input mesh but construct new skeletons and skinning weights rather than preserving artist-authored rigs. They also incur substantial generation latency and monetary cost, while monocular video supervision leaves depth and motion in occluded regions underconstrained.

Table~\ref{tab:method_comparison} organizes these methods by conditioning, scope, exemplar and duration control, asset preservation, and editability. This comparison distinguishes motion-generation scope from properties required for asset-centric authoring, including preservation of the supplied rig and revision of generated motion.

\section{Methodology}
\begin{figure}
\centering
\includegraphics[width=\linewidth]{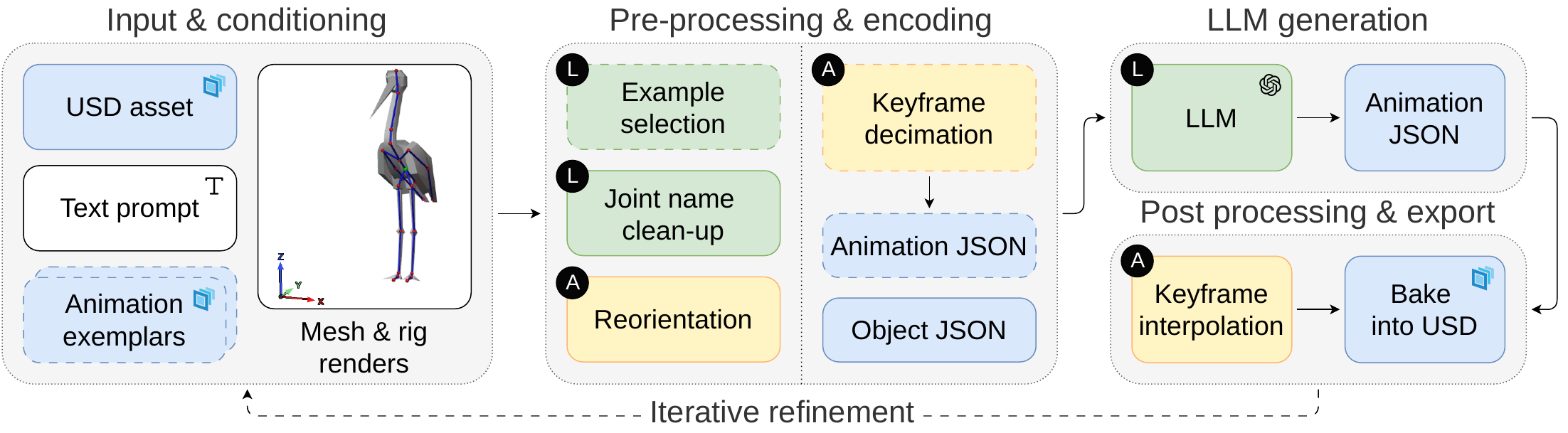}
\caption{Overview of the GenRA pipeline for prompt-conditioned animation of rigged USD assets. Green blocks (L) indicate LLM-assisted stages, yellow blocks (A) indicate algorithmic stages, and dashed blocks denote optional components.}
\label{fig:pipeline}
\end{figure}

Figure~\ref{fig:pipeline} provides an overview of the GenRA pipeline, which comprises input conditioning, preprocessing and encoding, LLM-based motion generation, and post-processing and export, with optional iterative refinement. The following sections describe each stage of this pipeline in detail.

\subsection{Input \& conditioning}
\label{sec:input}
The first stage of the pipeline is responsible for preparing the conditioning context for the LLM. Specifically, input comprises a base USD file containing a rigged 3D asset, a natural-language motion instruction, and a short description of the asset. Optional animation examples, each paired with a motion description, may also be supplied. Each animation example serves as an in-context demonstration of joint usage, temporal structure, transform magnitude, and target motion style. Note that if the input USD asset already contains animation, GenRA either refines it or discards it, depending on the user's intent.

The pipeline then extracts the rig and bind pose from the base file and additionally generates multiview renders of the provided model. Each rendered view depicts an untextured 3D mesh with a skeleton overlay and a color-coded axis gizmo. The mesh conveys the shape and proportions of the 3D model, the overlay relates joints to articulated regions, and the gizmo disambiguates the spatial orientation. Finally, each animation example is processed to extract motion data.

When a large motion library is available for the same underlying asset family, an optional semantic-selection stage may retrieve a small set of examples relevant to the requested motion. Such a library may include compatible rig variants that share a skeletal base but differ, for example, in auxiliary joints. Selection considers instruction-description similarity, compatibility of animated transform channels, the relevance of auxiliary joints, and manually assigned semantic and contextual tags. Although tailored to our setting, the metadata and selection framework can be adapted to other assets, rig conventions, and motions.

\subsection{Pre-processing \& encoding}
This stage converts the extracted rig, bind pose, and optional example motions into compact representations suitable for LLM inference. The following section describes how this information is serialized in detail.

\subsubsection{Encoding}
\label{sec:encoding}
\begin{figure*}[t]
\centering

\begin{minipage}[t]{0.48\linewidth}
{\scriptsize\bfseries Object JSON}

\begin{lstlisting}[
  language=json,
  aboveskip=0pt,
  belowskip=0pt,
  xleftmargin=0pt,
  frame=none
]
{
 "root": {
  "p": [0.0, 0.0, 0.0],
  "r": [0.0, 0.0, 0.0],
  "s": [1.0, 1.0, 1.0]
 },
 "root/hips": {
  "p": [0.0, 0.18, 0.0],
  "r": [0.0, 0.0, 0.0],
  "s": [1.0, 1.0, 1.0]
 }, ...
}
\end{lstlisting}
\end{minipage}
\hfill
\begin{minipage}[t]{0.48\linewidth}
{\scriptsize\bfseries Animation JSON}

\begin{lstlisting}[
  language=json,
  aboveskip=0pt,
  belowskip=0pt,
  xleftmargin=0pt,
  frame=none
]
{
 "root": {
  "0.00": {
   "p": [0.03, 0.01, -0.02],
   "r": [1.5, -3.0, 0.8]
  }, ...
 },
 "root/hips/spine/neck": {
  "2.50": {
   "r": [5.0, -10.0, 2.0]
  }, ...
 }, ...
}
\end{lstlisting}
\end{minipage}

\vspace{-0.5em}
\caption{Schematic Object JSON and Animation JSON representations. Object JSON encodes the skeletal hierarchy and bind pose; Animation JSON encodes motion keyframes and is used as both the input and output representation of the LLM.}
\label{fig:json-formats}
\end{figure*}

Building on the advancements of Huang et al.~\cite{huang2023realtime}, we provide the LLM with a compact serialization of the animation context. As shown in Figure~\ref{fig:json-formats}, the skeletal hierarchy and bind pose of the base model are encoded as Object JSON, and each example motion is encoded as Animation JSON.

Object JSON stores each joint under its full hierarchical name, such as \texttt{root/hips/spine/neck}. Each entry records the joint-local bind-pose translation, rotation, and scale, denoted by \texttt{p}, \texttt{r}, and \texttt{s}, thereby defining the rig's rest configuration. Animation JSON represents motion as sparse joint-local transform keyframes expressed as offsets from the bind pose. For each animated joint, timestamps map to the \texttt{p}, \texttt{r}, or \texttt{s} channels updated at that time. Note that prior to serialization, all transforms are converted to a right-handed, Z-up coordinate convention for consistency across assets. Additionally, to reduce context length, an LLM-assisted cleanup stage removes redundant affixes and technical prefixes or suffixes from joint names, preserving their anatomical and functional meaning. 

Expressing transforms in bind-relative space makes identity offsets correspond to the rest pose, so unchanged transform channels can be omitted. This reduces context length and encourages the LLM to model motion rather than reconstruct the rest configuration. Although rotations are typically represented by quaternions, we serialize them as Euler angles, which we empirically found more interpretable for the LLM. Finally, unlike Huang et al.~\cite{huang2023realtime}, whose representation primarily encodes root translation and child-joint rotation, our format supports translation, rotation, and scale at every joint. Per-joint translation and scaling broaden the representable motion space and enable richer non-rigid articulation.

\subsubsection{Keyframe decimation}
\label{sec:keyframe_decimation}
Directly serializing every frame of a dense motion $\mathcal{M}_i$ with $T_i$ frames and $J_i$ joints requires $\mathcal{O}(T_iJ_i)$ values and consumes a substantial portion of the LLM context, despite containing many nearly constant transformations and relatively few salient events. We therefore construct a sparse representation $\mathcal{K}_i$ by approximating each animated transformation channel with an error-bounded cubic B\'ezier curve, adapting Blender's F-Curve decimation algorithm and the keyframe removal method of Li~et~al.~\cite{li2005keyframe}.

The procedure is applied independently to each scalar translation, rotation, and scale channel. Let $x[n]$, $n=0,\ldots,T_i-1$, denote the value of one such channel at frame $n$. Constant channels are omitted, while each animated channel is normalized by its maximum absolute magnitude, yielding $\widehat{x}[n]$. The normalized samples $\mathbf{p}_n=(n,\widehat{x}[n])$ define a dense piecewise-linear curve with knots at the frame indices $n$, represented equivalently by degenerate cubic B\'ezier segments.

Consider a candidate knot $k$ with neighboring retained knots $a$ and $b$. Removing $k$ replaces the portion of the curve between $a$ and $b$ with a cubic segment:
\begin{equation*}
\begin{aligned}
    \mathbf{B}_k(u;\lambda_L,\lambda_R)
    ={}&(1-u)^3\mathbf{p}_a
    +3(1-u)^2u(\mathbf{p}_a+\lambda_L\mathbf{t}_a)\\
    &+3(1-u)u^2(\mathbf{p}_b+\lambda_R\mathbf{t}_b)
    +u^3\mathbf{p}_b,
    \qquad u\in[0,1],
\end{aligned}
\end{equation*}
where $\mathbf{t}_a$ and $\mathbf{t}_b$ are the fixed unit handle directions associated with the retained endpoints, and $\lambda_L$ and $\lambda_R$ are fitted scalar handle coefficients.

We greedily remove knots according to the reconstruction error of their replacement segments. Specifically, candidate removals are evaluated against fixed reference points sampled from the original dense curve, with $R=10$ samples per segment. For a candidate spanning retained knots $a$ and $b$, let $\{\mathbf{z}_\ell\}_{\ell\in\mathcal{L}_{ab}}$, $\mathbf{z}_\ell\in\mathbb{R}^2$, denote the reference samples covered by the candidate. For fitting, this sequence is parameterized by normalized cumulative chord length, assigning a local parameter $u_\ell\in[0,1]$ to each $\ell\in\mathcal{L}_{ab}$.

For each candidate knot $k$, the handle coefficients $\lambda_L$ and $\lambda_R$ are fitted by least squares, and the removal cost $c_k$ is defined as the maximum squared error over the same reference samples. Specifically,
\begin{equation*}
    \left(\lambda_L^\ast,\lambda_R^\ast\right)
    =
    \operatorname*{arg\,min}_{\lambda_L,\lambda_R}
    \sum_{\ell\in\mathcal{L}_{ab}}
    \left\|
        \mathbf{B}_k(u_\ell;\lambda_L,\lambda_R)
        - \mathbf{z}_\ell
    \right\|_2^2,
\end{equation*}
\begin{equation*}
    c_k
    =
    \max_{\ell\in\mathcal{L}_{ab}}
    \left\|
        \mathbf{B}_k(u_\ell;\lambda_L^\ast,\lambda_R^\ast)
        - \mathbf{z}_\ell
    \right\|_2^2.
\end{equation*}

\begin{figure*}[t]
    \centering
    \includegraphics[width=\textwidth]{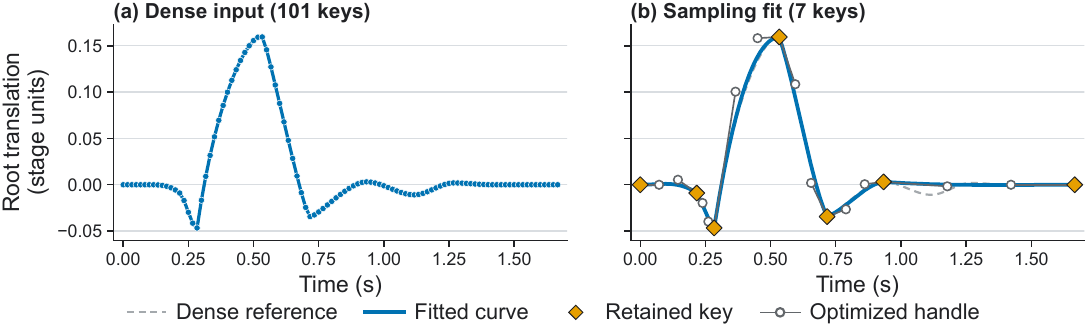}
    \caption{Illustration of channel-wise keyframe decimation at
    $\varepsilon_0^2=0.01$: (a) representative dense animation channel; (b) internal B\'ezier fit after decimation.}
    \label{fig:sampling_curve_example}
\end{figure*}

At each iteration, we remove the knot with the smallest cost $c_k$ and recompute costs of the affected neighboring knots. For a channel belonging to joint $j$, removal continues while the smallest candidate cost is below
\begin{equation*}
    \varepsilon_j^2
    = \varepsilon_0^2\left(1+0.1h_j\right),
\end{equation*}
where $\varepsilon_0^2$ is the root-joint base tolerance and $h_j$ is the joint depth. This makes the tolerance stricter near the root, where errors affect larger descendant subtrees, and looser toward distal joints. We use $\varepsilon_0^2=0.01$ by default. Figure~\ref{fig:sampling_curve_example} shows an example dense channel and its fitted sparse B\'ezier approximation.

After decimating the scalar channels, we take the union of their retained frame indices for each joint and transformation type. Because independent decimation may place keyframes for the same motion event at nearby frames, we consolidate the retained indices separately for each transformation type. Indices whose total temporal span does not exceed $\delta$ are clustered at their median frame, with $\delta=2$ by default. Each resulting keyframe stores the complete translation, rotation, or scale vector sampled from the original motion. We note that the fitted B\'ezier handles are used only during decimation and are not serialized, as further discussed in Section~\ref{sec:limitations}.

\subsection{LLM module}
After keyframe decimation, GenRA assembles a multimodal context comprising the asset description, Object JSON, multiview renders, motion instruction, and any Animation JSONs supplied as examples or as a source animation for refinement. Conditioned on this context, the LLM generates the output sparse motion $\mathcal{K}$ in the same Animation JSON format (see Section~\ref{sec:encoding}), associating the requested action with relevant joints, accounting for the propagation of parent transformations, and choosing the timestamps and transformation values needed to express the motion. The model thus provides implicit articulated control by reasoning about the rig motion and directly emitting local joint transformations.

Refinement uses the same mechanism but includes the current $\mathcal{K}$ and the requested modification in the context. The LLM returns a complete revised sparse animation, retaining existing keys where appropriate while replacing, removing, or appending others. The resulting Animation JSON is embedded in the USD asset and reused in subsequent refinement passes, thereby avoiding cumulative error from repeatedly resampling reconstructed dense curves.

Since the generation is performed entirely through inference-time conditioning, this approach requires no task-specific training or fine-tuning of the underlying LLM. Therefore it remains compatible in principle with any general-purpose multimodal LLM that provide sufficient context length and structured output.

\subsection{Post-processing}
\label{sec:post_processing}
This stage is responsible for converting the sparse motion $\mathcal{K}$ generated by the LLM into a dense skeletal animation by reconstructing missing frames for each joint via interpolation. We then invert the coordinate normalization and compose the resulting local transforms with the corresponding bind-pose transforms.

Specifically, translation and scale are interpolated per scalar channel using piecewise cubic B\'ezier curves with an auto-clamped handle construction adapted from Blender~\cite{blenderAutoHandles}. At each interior keyframe, the initial tangent slope is defined as the arithmetic mean of the adjacent secant slopes, each normalized by its corresponding keyframe interval. The handles are placed at one third of the adjacent intervals and subsequently clamped to reduce overshoot while preserving tangent continuity. This is equivalent to a cubic Hermite interpolant, since the handles encode shared endpoint derivatives and ensure \(C^1\) continuity~\cite{farin2002curves}.

Rotation keyframes are converted to unit quaternions and interpolated along the shortest rotational arc using spherical linear interpolation~\cite{shoemake1985animating}. A cubic smoothstep function is applied to the normalized segment parameter to produce gradual acceleration and deceleration within each keyframe interval. Finally, all reconstructed transforms are evaluated at every frame and authored as USD animation samples to the base file provided at the input stage (see Section~\ref{sec:input}).

\section{Evaluation}

We evaluate both the efficiency of GenRA's sparse motion representation and the performance of the complete animation-generation pipeline.

\subsection{Representation efficiency}
\begin{figure*}
    \centering
    \includegraphics[width=\textwidth]{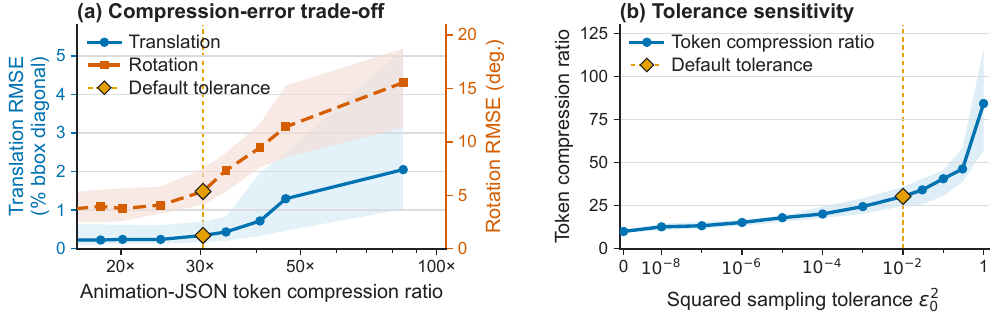}
\caption{Compression behavior showing: (a) translation and rotation error versus compression; (b) compression versus squared decimation tolerance. Lines show asset-level medians; bands denote 95\% CI. Scale is omitted since it is active in only 15 samples.}
    \label{fig:compression_summary}
\end{figure*}

To evaluate how effectively keyframe decimation (see Section~\ref{sec:keyframe_decimation}) reduces the LLM context while preserving source motion, we use 125 representative animations sampled from the Articulation-XL-2.0 dataset~\cite{song2025magicarticulate}. Specifically, we vary the tolerance $\varepsilon_0^2$ from $0$ to $1$, serialize each motion's sparse representation, and reconstruct it on the original temporal grid using the interpolation stage described in Section~\ref{sec:post_processing}. Token compression is measured as the ratio between the \texttt{o200k\_base} token counts of the original dense and sparse Animation JSON representations. Translation error is measured as vector root mean square error (RMSE) normalized by the asset's bounding-box diagonal, and rotation error as quaternion geodesic RMSE in degrees.

Figure~\ref{fig:compression_summary} jointly characterizes reconstruction fidelity and tolerance sensitivity. Median compression increases from $10\times$ at $\varepsilon_0^2=0$ to $84\times$ at $\varepsilon_0^2=1$, with a corresponding increase in translation and rotation errors. Note that at $\varepsilon_0^2=0$, decimation still omits constant channels and clusters redundant samples, resulting in the compression ratio above $1\times$. At the default tolerance $\varepsilon_0^2=0.01$, a median compression of $30\times$ (95\% CI: $25$--$36\times$) is achieved, while median translation and rotation errors remain $0.344\%$ of the bounding-box diagonal and $5.36^{\circ}$, respectively. We therefore adopt $\varepsilon_0^2=0.01$ as the default, balancing context reduction against the reconstruction error observed at higher tolerances.

\subsection{Generation performance}
We evaluate GenRA primarily through blind human preference judgments that jointly assess prompt adherence and motion quality. This choice reflects the limited applicability of existing automatic metrics to our setting. In particular, standard motion-generation metrics typically assume canonical skeletons, paired ground-truth motions, or pretrained motion embeddings, none of which reliably transfer to diverse rigged assets and short articulated motions. 

Generic video benchmarks such as VBench~\cite{huang2024vbench} are likewise ill-suited: although they measure rendered video quality and text--video consistency, they do not directly capture prompt-specific joint behavior or preservation of the input asset. Moreover, in preliminary experiments, VBench scores showed only weak agreement with human judgments.

\subsubsection{Human-evaluation protocol}
We compare GenRA with Puppeteer~\cite{song2025puppeteer}, which, to the best of our knowledge, is the only state-of-the-art open-source method that supports text-conditioned, rig-based animation of diverse object classes. We use its official implementation and recommended video-generation API.

From Articulation-XL-2.0~\cite{song2025magicarticulate}, a large-scale dataset of rigged 3D models, we select representative categories spanning tools and mechanisms, characters and blobs, humanoids, plants, household objects, animals, and vehicles or robots. Within each category, we filter for assets with meaningful joint names and high-quality meshes, then randomly sample eligible models to obtain 40 assets. For each asset, we define three prompts and run three stochastic trials per prompt for each method, yielding 360 GenRA--Puppeteer animation pairs. To minimize prompt-selection bias, GPT-5.4 generates the prompts once using medium reasoning effort, conditioned on the asset name, category, and four multiview renders. The same prompts are used for both methods and all trials.

Both methods receive the same asset and prompt through their native interfaces. Specifically, GenRA receives the original rigged USD; Puppeteer receives the corresponding static textured mesh. For Puppeteer, we again use GPT-5.4 to select the most informative prompt-specific view from eight labeled renders that is fixed across trials. Kling v2.5 Turbo is then used to generate a five-second image-to-video prior, against which Puppeteer optimizes the rig motion. We note that any existing animations are discarded, and neither method receives exemplar animations, making the comparison zero-shot.

For evaluation, we conduct a blind pairwise preference study with 27 raters from our organization. For each pair, the two methods are assigned anonymized labels at random. Raters view the common prompt and both animations and select animation A, animation B, or a tie. They judge overall preference based on prompt adherence and motion quality, disregarding static appearance and rendering differences and not penalizing unusual or physically implausible motion when explicitly requested. Each pair is evaluated by three distinct raters, and each rater evaluates 40 pairs, yielding a total of 1,080 judgments.

\subsubsection{Human-evaluation results}
\begin{figure*}[t]
    \centering
    \includegraphics[width=\textwidth]{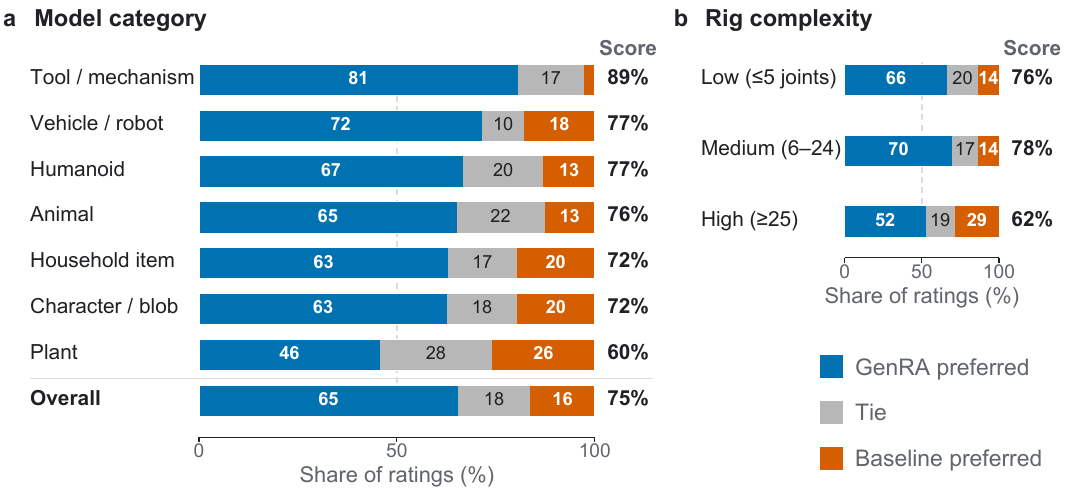}
    \caption{Human-preference outcomes by (a) model category and (b) rig complexity. Values at right report the tie-aware preference rate.}
    \label{fig:preference_breakdown}
\end{figure*}

Across the 1,080 judgments, GenRA receives 706 preferences, compared with 176 for Puppeteer and 198 ties. This corresponds to an overall tie-aware preference rate of $(W+0.5T)/(W+L+T)=74.5\%$ (95\% CI: $68.5$--$80.2\%$), where $W$, $L$, and $T$ denote wins, losses, and ties, respectively, and a non-tie preference rate of $80.0\%$. As shown in Figure~\ref{fig:preference_breakdown}, GenRA is preferred in every model category and rig-complexity group. Notably, preference margins are largest for tools and mechanisms and for rigs of low or medium complexity, but narrow for rigs with at least 25 joints.

The results are also broadly distributed across individual assets and raters. GenRA exceeds the $50\%$ tie-aware threshold on 36 of the 40 assets, with a median asset-level preference rate of $76.9\%$ (IQR: $63.0$--$87.0\%$). At the individual-rater level, all 27 raters yield preference rates above $50\%$. Across individual pairs, 272 of 360 obtain a tie-aware score above $50\%$. The aggregate result is insensitive to any one asset or evaluator: leave-one-asset-out estimates range from $73.9\%$ to $75.5\%$, and leave-one-rater-out estimates range from $73.8\%$ to $75.0\%$.

\subsubsection{Qualitative evaluation}

\begin{figure*}[t]
    \centering
    \includegraphics[width=\textwidth]{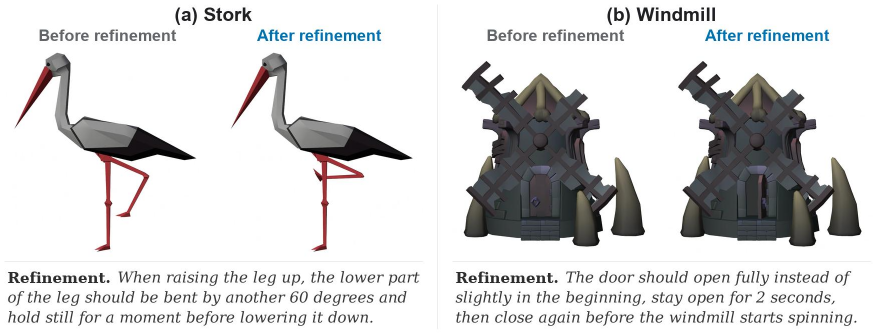}
    \caption{Representative localized refinements. Each panel compares
    representative frames before and after the displayed natural-language
    instruction.}
    \label{fig:iterative_refinement}
\end{figure*}

Beyond zero-shot generation, we qualitatively evaluate iterative language-based refinement. Figure~\ref{fig:iterative_refinement} shows representative refinements in which the prompts restrict edits to named joints and temporal intervals, modify individual limbs, and impose quantitative targets such as angles or displacements. Successive instructions can be composed over multiple turns while preserving non-targeted joints and intervals from the preceding animation.

We further evaluate few-shot generation on our proprietary character for which a library of high-quality animations is available. As noted before, these demonstrations condition asset-specific behavior and style. Qualitative examples show greater motion specificity and stylistic consistency than zero-shot generation across prompts of varying complexity. Complete sequences, comparisons, and interactive demonstrations are provided on the project page.

\subsubsection{Generation efficiency}
\begin{figure}[b]
    \centering
    \includegraphics[width=0.8\textwidth]{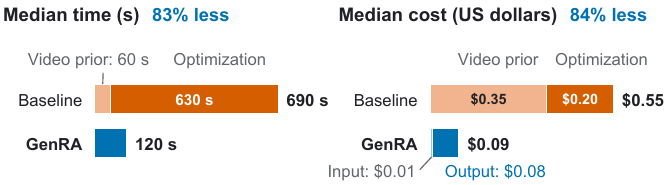}
    \caption{Median end-to-end generation time and cloud processing cost per animation across 360 asset--prompt--trial runs per method.}
    \label{fig:generation_efficiency}
\end{figure}

Additionally, for each method, we measure end-to-end time and cloud processing cost for all 360 asset--prompt--trial runs and report the median across runs.\footnote{Measurements reflect the evaluated deployment and provider pricing as of April~17, 2026, and are not hardware- or price-invariant.} 
Under this setup, GenRA reduces median generation time by $83\%$ and median processing cost by $84\%$ relative to Puppeteer. 

As shown in Figure~\ref{fig:generation_efficiency}, median end-to-end time and cost per animation were 120\,s and \$0.09 for GenRA, versus 690\,s and \$0.55 for Puppeteer. GenRA used GPT-5.4 with medium reasoning and Flex processing; the median request comprised 6,420 input and 10,450 output tokens, corresponding to \$0.09 at \$1.25 and \$7.50 per million tokens, respectively. Puppeteer's cost comprised \$0.35 for 60\,s of KlingAI video-prior generation and \$0.20 for 630\,s of optimization on an 80\,GB NVIDIA A100 SXM4 rented from Vast.ai at approximately \$1.14 per GPU-hour. 

\section{Discussion}

\begin{figure*}[t]
    \centering
    \includegraphics[width=\textwidth]{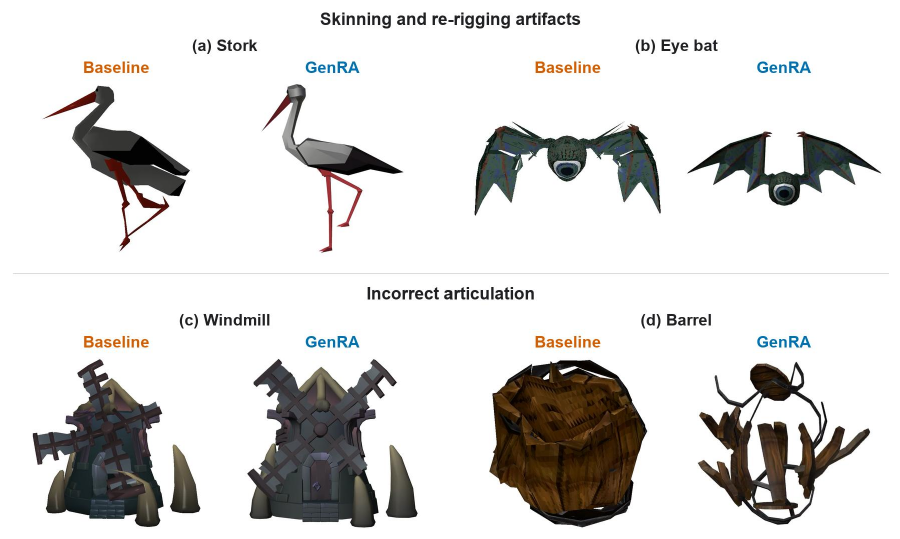}
    \caption{Representative Puppeteer failure cases compared with GenRA. Note the distorted stork limbs and eye-bat wings (top), and the structurally inconsistent windmill and barrel articulation (bottom). Minor appearance differences reflect the use of different rendering engines.}
    \label{fig:failure_modes}
\end{figure*}

The observed category-level trends likely reflect the different representations used by the two methods. Qualitatively, GenRA follows fine-grained instructions more closely and better preserves asset-specific articulation, particularly for tools and mechanisms whose motion is strongly constrained by their structure. In contrast, Puppeteer's video prior can produce more natural motion for some organic actions, but re-rigging and optimization stages may introduce skinning artifacts and mechanically inconsistent articulation, as illustrated in Figure~\ref{fig:failure_modes}. 

\subsection{Limitations and future work}
\label{sec:limitations}
Despite the discussed advancements, the narrower margins for plants and high-complexity rigs suggest that GenRA remains generally less reliable on deep skeletal structures with many strongly coupled joints, likely reflecting the difficulty an LLM faces in coordinating many coupled joints across deep hierarchies, where local-joint motion generation implicitly requires inverse-kinematics-like coordination. This limitation motivates future investigation of tool-augmented generation, explicit kinematic solvers, and stronger structural priors.

Another limitation is the sparse motion representation. While GenRA uses B\'ezier curves during both pre- and post-processing, the underlying LLM neither receives nor generates curve handles. As a result, exemplar-specific, fine-grained interpolation is not preserved, and all outputs effectively use the same reconstruction procedure. Including B\'ezier handles or tangents could reduce this information loss and support higher-fidelity conditioning and generation.

Finally, our benchmark is limited to assets with semantically meaningful joint names and a single overall preference judgment from internal raters. This leaves performance on weakly annotated rigs untested, prevents separate quantitative measurement of prompt adherence and motion quality, and does not establish generalization to external professional animators. Future work could address these limitations through broader evaluation procedures.

\section{Conclusion}
We presented GenRA, an end-to-end framework for generating and refining skeletal animation directly on diverse user-provided rigged USD assets. GenRA preserves the original geometry, rig hierarchy, and skinning, and writes editable animation back into the source asset without auto-rigging or retargeting. Its sparse joint-space representation supports per-joint translation, rotation, and scale; detailed prompt and duration control; optional motion exemplars; and iterative language-based refinement of specific joints, time intervals, and quantitative motion properties. Because generation relies entirely on inference-time conditioning, GenRA requires no task-specific training or fine-tuning and is, in principle, compatible with general-purpose multimodal LLMs that support sufficient context length and structured output.

In 1,080 blind human judgments across 40 diverse assets, GenRA achieves a $74.5\%$ tie-aware preference rate over Puppeteer and is preferred in every evaluated model category and rig-complexity group. The results indicate strong prompt adherence and cleaner asset-specific articulation, particularly for motions constrained by the asset's mechanics. Under the evaluated deployment configuration, GenRA also reduces median generation time by $83\%$ and median processing cost by $84\%$.

\subsection*{Data availability}

Additional qualitative comparisons, refinement and few-shot examples, and interactive demonstrations are provided on the project page \url{https://macpaw.github.io/GenRA/}.

The source code for the implementation is available at GitHub \url{https://github.com/MacPaw/GenRA}. 

Evaluation data along with rater judgments are available at Hugging Face \url{https://huggingface.co/datasets/macpaw-research/GenRA-human-eval}. 

\bibliographystyle{splncs04}
\bibliography{main}

@misc{khani2025motiongeneration,
  author        = {Khani, Aliasghar and Rampini, Arianna and Roy, Bruno and Nadela, Larasika and Kaplan, Noa and Atherton, Evan and Cheung, Derek and Bibliowicz, Jacky},
  title         = {Motion Generation: A Survey of Generative Approaches and Benchmarks},
  year          = {2025},
  eprint        = {2507.05419},
  archivePrefix = {arXiv},
  primaryClass  = {cs.CV},
  doi           = {10.48550/arXiv.2507.05419},
}

@inproceedings{song2025puppeteer,
  author    = {Song, Chaoyue and Li, Xiu and Yang, Fan and Xu, Zhongcong and Wei, Jiacheng and Liu, Fayao and Feng, Jiashi and Lin, Guosheng and Zhang, Jianfeng},
  title     = {{Puppeteer}: Rig and Animate Your {3D} Models},
  booktitle = {Advances in Neural Information Processing Systems},
  volume    = {38},
  pages     = {72152--72184},
  year      = {2025},
  doi       = {10.52202/085713-2422}
}

@inproceedings{jiang2024animate3d,
  author    = {Jiang, Yanqin and Yu, Chaohui and Cao, Chenjie and Wang, Fan and Hu, Weiming and Gao, Jin},
  title     = {{Animate3D}: Animating Any {3D} Model with Multi-view Video Diffusion},
  booktitle = {Advances in Neural Information Processing Systems},
  volume    = {37},
  pages     = {125879--125906},
  year      = {2024},
  publisher = {Curran Associates, Inc.},
  doi       = {10.52202/079017-3999}
}

@inproceedings{zhang2024fourdiffusion,
  author    = {Zhang, Haiyu and Chen, Xinyuan and Wang, Yaohui and Liu, Xihui and Wang, Yunhong and Qiao, Yu},
  title     = {{4Diffusion}: Multi-view Video Diffusion Model for {4D} Generation},
  booktitle = {Advances in Neural Information Processing Systems},
  volume    = {37},
  pages     = {15272--15295},
  year      = {2024},
  publisher = {Curran Associates, Inc.},
  doi       = {10.52202/079017-0488}
}

@article{zhu2024humanmotionsurvey,
  author  = {Zhu, Wentao and Ma, Xiaoxuan and Ro, Dongwoo and Ci, Hai and Zhang, Jinlu and Shi, Jiaxin and Gao, Feng and Tian, Qi and Wang, Yizhou},
  title   = {Human Motion Generation: A Survey},
  journal = {IEEE Transactions on Pattern Analysis and Machine Intelligence},
  volume  = {46},
  number  = {4},
  pages   = {2430--2449},
  year    = {2024},
  doi     = {10.1109/TPAMI.2023.3330935}
}

@inproceedings{zhang2026rigmo,
  author    = {Zhang, Hao and Luo, Jiahao and Wan, Bohui and Zhao, Yizhou and Li, Zongrui and Vasilkovsky, Michael and Wang, Chaoyang and Wang, Jian and Ahuja, Narendra and Zhou, Bing},
  title     = {{RigMo}: Unifying Rig and Motion Learning for Generative Animation},
  booktitle = {Proceedings of the IEEE/CVF Conference on Computer Vision and Pattern Recognition (CVPR)},
  pages     = {25438--25449},
  year      = {2026},
  url       = {https://openaccess.thecvf.com/content/CVPR2026/html/Zhang_RigMo_Unifying_Rig_and_Motion_Learning_for_Generative_Animation_CVPR_2026_paper.html}
}

@inproceedings{zhu2026motiongpt3,
  author    = {Zhu, Bingfan and Jiang, Biao and Wang, Sunyi and Tang, Shixiang and Chen, Tao and Luo, Linjie and Zheng, Youyi and Chen, Xin},
  title     = {{MotionGPT3}: Human Motion as a Second Modality},
  booktitle = {International Conference on Learning Representations},
  pages     = {12631--12657},
  year      = {2026},
  url       = {https://proceedings.iclr.cc/paper_files/paper/2026/hash/1551c01d7a3d0bf21e2518331e9f7074-Abstract-Conference.html}
}

@inproceedings{gat2025anytop,
  author    = {Gat, Inbar and Raab, Sigal and Tevet, Guy and Reshef, Yuval and Bermano, Amit Haim and Cohen-Or, Daniel},
  title     = {{AnyTop}: Character Animation Diffusion with Any Topology},
  booktitle = {ACM SIGGRAPH 2025 Conference Papers},
  pages     = {13:1--13:10},
  year      = {2025},
  publisher = {Association for Computing Machinery},
  doi       = {10.1145/3721238.3730621},
}

@article{zhong2025sketch2anim,
  author    = {Zhong, Lei and Guo, Chuan and Xie, Yiming and Wang, Jiawei and Li, Changjian},
  title     = {{Sketch2Anim}: Towards Transferring Sketch Storyboards into {3D} Animation},
  journal   = {ACM Transactions on Graphics},
  volume    = {44},
  number    = {4},
  pages     = {74:1--74:15},
  year      = {2025},
  doi       = {10.1145/3731167},
}

@misc{zhang2024motionavatar,
  author        = {Zhang, Zeyu and Wang, Yiran and Wu, Biao and Chen, Shuo and Zhang, Zhiyuan and Huang, Shiya and Zhang, Wenbo and Fang, Meng and Chen, Ling and Zhao, Yang},
  title         = {Motion Avatar: Generate Human and Animal Avatars with Arbitrary Motion},
  year          = {2024},
  eprint        = {2405.11286},
  archivePrefix = {arXiv},
  doi           = {10.48550/arXiv.2405.11286},
}

@misc{huang2023realtime,
  author        = {Huang, Han and De La Torre, Fernanda and Fang, Cathy Mengying and Banburski-Fahey, Andrzej and Amores, Judith and Lanier, Jaron},
  title         = {Real-time Animation Generation and Control on Rigged Models via Large Language Models},
  year          = {2023},
  eprint        = {2310.17838},
  archivePrefix = {arXiv},
  doi           = {10.48550/arXiv.2310.17838},
}

@misc{huang2025animax,
  author        = {Huang, Zehuan and Feng, Haoran and Sun, Yangtian and Guo, Yuanchen and Cao, Yanpei and Sheng, Lu},
  title         = {{AnimaX}: Animating the Inanimate in {3D} with Joint Video-Pose Diffusion Models},
  year          = {2025},
  eprint        = {2506.19851},
  archivePrefix = {arXiv},
  doi           = {10.48550/arXiv.2506.19851},
}

@inproceedings{xie2026animamimic,
  author    = {Xie, Tianyi and Chen, Yunuo and Guo, Yaowei and Yang, Yin and Zhou, Bolei and Terzopoulos, Demetri and Jiang, Ying and Jiang, Chenfanfu},
  title     = {{AniMimic}: Imitating {3D} Animation from Video Priors},
  booktitle = {Proceedings of the IEEE/CVF Conference on Computer Vision and Pattern Recognition (CVPR)},
  pages     = {40266--40276},
  year      = {2026},
  url       = {https://openaccess.thecvf.com/content/CVPR2026/html/Xie_AniMimic_Imitating_3D_Animation_from_Video_Priors_CVPR_2026_paper.html}
}

@inproceedings{li2005keyframe,
  author    = {Li, Shiyu and Okuda, Masahiro and Takahashi, Shinichi},
  title     = {Embedded Key-Frame Extraction for {CG} Animation by Frame Decimation},
  booktitle = {2005 IEEE International Conference on Multimedia and Expo},
  pages     = {1404--1407},
  year      = {2005},
  publisher = {IEEE},
  doi       = {10.1109/ICME.2005.1521693}
}

@inproceedings{song2025magicarticulate,
  author    = {Song, Chaoyue and Zhang, Jianfeng and Li, Xiu and Yang, Fan and Chen, Yiwen and Xu, Zhongcong and Liew, Jun Hao and Guo, Xiaoyang and Liu, Fayao and Feng, Jiashi and Lin, Guosheng},
  title     = {{MagicArticulate}: Make Your {3D} Models Articulation-Ready},
  booktitle = {2025 IEEE/CVF Conference on Computer Vision and Pattern Recognition (CVPR)},
  pages     = {15998--16007},
  year      = {2025},
  publisher = {IEEE},
  doi       = {10.1109/CVPR52734.2025.01491},
}

@inproceedings{lee2025dragon,
  author    = {Lee, Wonkwang and Jeong, Jongwon and Moon, Taehong and Kim, Hyeon-Jong and Kim, Jaehyeon and Kim, Gunhee and Lee, Byeong-Uk},
  title     = {How to Move Your Dragon: Text-to-Motion Synthesis for Large-Vocabulary Objects},
  booktitle = {Proceedings of the 42nd International Conference on Machine Learning},
  series    = {Proceedings of Machine Learning Research},
  volume    = {267},
  pages     = {33110--33128},
  year      = {2025},
  publisher = {PMLR},
  url       = {https://proceedings.mlr.press/v267/lee25j.html}
}

@inproceedings{wang2025animo,
  author    = {Wang, Xuan and Ruan, Kai and Zhang, Xing and Wang, Gaoang},
  title     = {{AniMo}: Species-Aware Model for Text-Driven Animal Motion Generation},
  booktitle = {2025 IEEE/CVF Conference on Computer Vision and Pattern Recognition (CVPR)},
  pages     = {1929--1939},
  year      = {2025},
  publisher = {IEEE},
  doi       = {10.1109/CVPR52734.2025.00186},
}

@misc{pixar2026usdintro,
  author       = {{Pixar Animation Studios}},
  title        = {Introduction to {USD}},
  year         = {2026},
  howpublished = {OpenUSD documentation},
  url          = {https://openusd.org/release/intro.html},
  note         = {Accessed 2026-07-20}
}

@article{mourot2022survey,
  author  = {Mourot, Lucas and Hoyet, Ludovic and Le Clerc, Fran{\c{c}}ois and Schnitzler, Fran{\c{c}}ois and Hellier, Pierre},
  title   = {A Survey on Deep Learning for Skeleton-Based Human Animation},
  journal = {Computer Graphics Forum},
  volume  = {41},
  number  = {1},
  pages   = {122--157},
  year    = {2022},
  doi     = {10.1111/cgf.14426}
}

@inproceedings{jacobson2014skinning,
  author    = {Jacobson, Alec and Deng, Zhigang and Kavan, Ladislav and Lewis, J. P.},
  title     = {Skinning: Real-Time Shape Deformation},
  booktitle = {ACM SIGGRAPH 2014 Courses},
  pages     = {24:1--24:1},
  year      = {2014},
  publisher = {Association for Computing Machinery},
  doi       = {10.1145/2614028.2615427}
}

@article{baran2007automatic,
  author  = {Baran, Ilya and Popovi{\'c}, Jovan},
  title   = {Automatic Rigging and Animation of {3D} Characters},
  journal = {ACM Transactions on Graphics},
  volume  = {26},
  number  = {3},
  pages   = {72:1--72:8},
  year    = {2007},
  doi     = {10.1145/1276377.1276467}
}

@inproceedings{cohan2024flexible,
  author    = {Cohan, Setareh and Tevet, Guy and Reda, Daniele and Peng, Xue Bin and van de Panne, Michiel},
  title     = {Flexible Motion In-betweening with Diffusion Models},
  booktitle = {ACM SIGGRAPH 2024 Conference Papers},
  pages     = {69:1--69:9},
  year      = {2024},
  publisher = {Association for Computing Machinery},
  doi       = {10.1145/3641519.3657414}
}

@inproceedings{guo2022generating,
  author    = {Guo, Chuan and Zou, Shihao and Zuo, Xinxin and Wang, Sen and Ji, Wei and Li, Xingyu and Cheng, Li},
  title     = {Generating Diverse and Natural {3D} Human Motions from Text},
  booktitle = {2022 IEEE/CVF Conference on Computer Vision and Pattern Recognition (CVPR)},
  pages     = {5142--5151},
  year      = {2022},
  publisher = {IEEE},
  doi       = {10.1109/CVPR52688.2022.00509},
}

@article{zhang2024motiondiffuse,
  author  = {Zhang, Mingyuan and Cai, Zhongang and Pan, Liang and Hong, Fangzhou and Guo, Xinying and Yang, Lei and Liu, Ziwei},
  title   = {{MotionDiffuse}: Text-Driven Human Motion Generation with Diffusion Model},
  journal = {IEEE Transactions on Pattern Analysis and Machine Intelligence},
  volume  = {46},
  number  = {6},
  pages   = {4115--4128},
  year    = {2024},
  doi     = {10.1109/TPAMI.2024.3355414}
}

@inproceedings{huang2024vbench,
  author    = {Huang, Ziqi and He, Yinan and Yu, Jiashuo and Zhang, Fan and Si, Chenyang and Jiang, Yuming and Zhang, Yuanhan and Wu, Tianxing and Jin, Qingyang and Chanpaisit, Nattapol and Wang, Yaohui and Chen, Xinyuan and Wang, Limin and Lin, Dahua and Qiao, Yu and Liu, Ziwei},
  title     = {{VBench}: Comprehensive Benchmark Suite for Video Generative Models},
  booktitle = {2024 IEEE/CVF Conference on Computer Vision and Pattern Recognition (CVPR)},
  pages     = {21807--21818},
  year      = {2024},
  publisher = {IEEE},
  doi       = {10.1109/CVPR52733.2024.02060},
}

@book{farin2002curves,
  author    = {Farin, Gerald},
  title     = {Curves and Surfaces for {CAGD}: A Practical Guide},
  edition   = {5},
  publisher = {Morgan Kaufmann},
  address   = {San Francisco, CA},
  year      = {2002},
  doi       = {10.1016/B978-1-55860-737-8.X5000-5}
}

@inproceedings{shoemake1985animating,
  author    = {Shoemake, Ken},
  title     = {Animating Rotation with Quaternion Curves},
  booktitle = {Proceedings of the 12th Annual Conference on
               Computer Graphics and Interactive Techniques},
  series    = {SIGGRAPH '85},
  pages     = {245--254},
  publisher = {Association for Computing Machinery},
  address   = {New York, NY, USA},
  year      = {1985},
  doi       = {10.1145/325334.325242}
}

@misc{blenderAutoHandles,
  author       = {{Blender Foundation}},
  title        = {Blender: Automatic {B\'ezier} Handle Computation},
  howpublished = {Blender source code},
  year         = {2026},
  url          = {https://github.com/blender/blender/blob/main/source/blender/blenkernel/intern/curve_bezier.cc},
  note      = {Accessed 2026-07-27},
}
\end{document}